# ALGORITHMIC ENTRENCHMENT:
# the embedding of AI in cultural production

Mauricio Figueroa[1]

## Abstract

*This article examines how generative technologies become embedded within the institutional and creative contexts of cultural production. It introduces the concept of algorithmic entrenchment to illuminate the process through which generative systems move from novel and contested technologies to embedded components of creative workflows and, ultimately, default infrastructural elements of cultural production. The entrenchment is not inevitable. Collective bargaining and the disciplining power of copyright offer two mechanisms through which the effects can be mitigated or redirected. The former opens a space in which human actors can voice and shape the conditions of technological adoption; the latter helps preserve a space in which human contribution remains a condition of protection amid expanding synthetic production. Neither, however, offers a complete answer. The article identifies two further configurations that demand future attention: quasi-vertical integration between AI providers and cultural producers, and aesthetic feedback loops. Algorithmic entrenchment brings these developments into view, while addressing their implications remains a task for future cultural policy and academic inquiry.*

***

[1] Assistant Professor of Law, Durham University, mauricio.figueroa@durham.ac.uk,

# I. Introduction

Generative artificial intelligence has spread through the cultural and creative sectors with remarkable speed. In doing so, it has unsettled how artists work, how their labor is organized and valued, and what it means to call a piece of work one’s own. The effects of generative technologies on cultural production speak to deeper concerns related to the erosion of human creativity or in the possibility that algorithms might displace human creators as authors. This article suggests that such framings, while not misplaced, overlook a more fundamental transformation: the gradual embedding of generative systems within the normative and organizational contexts that structure creative work. Their overriding aim is to secure a stable, taken-for-granted position within existing workflows of the creative economy. To bring this process into view, the article introduces the concept of algorithmic entrenchment. The term is meant to capture how generative technologies come to be woven into established pipelines of cultural production, not simply as tools, but as default infrastructural elements that reshape expectations about how creative work is effectively done and under what conditions. This article advances two policy mechanisms as concrete points of intervention for contesting the unchecked expansion of algorithmic entrenchment in creative industries: strengthening collective labor organization and applying existing copyright structures to place raw synthetic content in the public domain.

### *Content*

The article begins by situating generative technologies within longer histories of iterative and repetitive creative processes, emphasizing that prior to the advent of generative technologies, cultural works were embedded in material and organizational systems that facilitated imitation and reuse. It then examines the contractual frameworks organizing contemporary generative platforms, showing how these frameworks point less toward redefining authorship than toward ensuring that such systems become indispensable components of cultural production. Bringing these strands together, the article elaborates algorithmic entrenchment as an analytic lens for understanding how generative systems acquire habitual force by settling into existing institutional roles.

Once the analysis has brought the emergence of algorithmic entrenchment as a sociotechnical phenomenon in the realm of cultural production, it illuminates two potential ways to counter its unchecked expansion. The first route is collective bargaining, where the Writers Guild of America serves as a useful example to illustrate the role of unions in the creative sector against the unchecked introduction of technologies. The other mechanism concerns copyright as a policing boundary shaping incentives for cultural producers against the enlarged volume of content created with generative technologies. The potential inclusion in the public domain could incentivize cultural producers to differentiate their commercial outputs through greater human intervention and curation. The paper acknowledges that the public domain would not prevent algorithmic entrenchment altogether, but it can influence where value is generated within increasingly synthetic production processes, potentially strengthening the relative economic and cultural significance of demonstrable human creative contributions while allowing otherwise repetitive synthetic abundance, mostly generated by individual users, to circulate as a common.

The paper concludes by highlighting areas that demand further policy intervention but that cannot be fully captured in the present proposal. Yet algorithmic entrenchment serves as a lens through which these issues can be surfaced: quasi-vertical integration between cultural producers and AI providers, and the formation of aesthetic loops through the increasing circulation and reuse of synthetic content.

### ***Scope and limitations***

This contribution is concerned with the adoption and use of generative technologies within cultural industries and, accordingly, does not extend its analysis to their adoption in other sectors, such as manufacturing, government services, healthcare, surveillance, finance, etc. This delimitation is methodological as the paper is concerned with the implications that arise when generative systems become embedded in processes of cultural production and when their outputs are subsequently circulated to audiences in cultural markets.

Similarly, the analysis is not directly concerned nor does it seek to resolve the broader concerns surrounding web scrapping and the training of Artificial Intelligence (AI) systems (See, e.g., Solove & Hartzog, 2025; Solow-Niederman, 2026), including the use of synthetic data in AI training (Jacobsen, 2023). While this piece acknowledges that the ingestion of data is certainly part of the wider context of algorithmic entrenchment, the focus instead lies downstream on the production and circulation of synthetic outputs.

The terminology used throughout aims to reflect this focus. The terms *algorithmic systems*, *generative systems*, and *generative models* are used to refer to generative AI as a technology or set of prompt-based technologies incorporated into creative processes. The term *AI providers*, by contrast, refers primarily to the major technology companies as actors that commercialize these systems. This term does not disregard their role as developers of generative models; rather, it foregrounds their position in the analysis as traders of technological infrastructures and services. This precision is important to the paper’s concern with the organizational and market relationships through which generative technologies become embedded in cultural production.

A final limitation concerns the level of analysis. The paper considers cultural industries and creators primarily in aggregate, with an emphasis on the wider organizational and economic structures through which generative technologies are adopted. This aggregate perspective should not be understood as diminishing the importance of individual creators or the differentiated experiences of creative workers. Rather, it reflects the paper’s primary concern with the structural conditions that warrant policy intervention.

## II. Repetition as historical but automation as unprecedented

Repetition is neither novel nor incidental to cultural production, but automation transforms the conditions under which repetition occurs. This section explains how repetition is a variable that generative technologies make full use of, bringing it to a wider scale. In doing so, it will reframe the context needed for understanding algorithmic entrenchment as a sociotechnical process of habituation and the ways to counter its unchecked expansion.

Contemporary unease surrounding generative technologies is, to one degree or another, grounded in the critiques of repetition and sameness in cultural production, with corrosive effects on originality and the valuation of creative labor (Center for Research on Foundation Models, 2021; Andriole, 2024; AbuMusab, 2024). These critiques are not concerned with repetition or iteration per se, but with the fact that machines are now producing original-seeming outputs with little human intervention and at great scale.

The concerns over automation are ultimately intertwined with concerns of imitation and sameness. Particularly, empirical research has demonstrated the difficulties to distinguish machine-generated outputs from human-made counterparts (Gunser et al., 2021; Oksanen et al., 2023; Stanford University, 2024). Moreover, researchers have documented that when observers are unaware of an artwork’s origin, they may systematically prefer AI-generated artworks over stylistically similar works created by human artists (Van Hees et al., 2025). Those preferences can shift, however, once observers learn that the content is synthetic (Agudo et al., 2022). The resulting tensions between the perceived quality of these outputs and their mode of production places questions of legitimacy and authenticity at the center of debates surrounding generative technologies. The convergence of repetition and automation in generative systems complicates any straightforward justification of their use or of their participation in the creation of content. In other words, there are concerns over the nature of automation, refocusing on the question of *when*, if at all, such intervention may be justifiable or permissible. On a different level, there are questions that point to the need to locate the precise role of the generative systems in the creative process, which is not an easy endeavor.

Technical explanations of prompt-completion systems illuminate the recursive patterns that allow generative systems to probabilistically determine the most likely subsequent token, such as words or pixels (Bender et al., 2021; G. F. Marcus, 2024); or, using the terminology of computer science, through autoregressive language modeling and statistical distribution (Brown et al., 2020). At its core, this account is predicated on the premise that there is original, legitimately produced content that, once incorporated into training datasets, becomes available for reuse by generative systems, producing outputs that imitate their sources, but that becomes walled off by intellectual property rights once it is assembled and put into production. (Solow-Niederman, 2026).

The relationality between repetition and automation becomes consequential (and more difficult to disaggregate), when one analyzes evidence of generative models reproducing pre-existing cultural works. Evidence from image-generation systems, including Midjourney and DALL·E 3, points to instances of duplication (G. Marcus & Southen, 2024), while investigative reporting has revealed the large-scale, and at times unauthorized, use of copyrighted books in training datasets by companies such as Meta and Bloomberg (Reisner, 2023). The same underlying practice of creating synthetic content affects the cultural material being reproduced and symbolizes the automated processes through which it is produced.

To complicate matters further, automation in its broader sense is not itself a novel feature of cultural production or cultural markets. Automation as form of production as emerged in parallel with repetition, and that is one the reasons why generative models trigger concerns on both grounds. While imitation has been part of creative practice as a constant, automation has been a variable that has changed over time in terms of extent/format and scale. Artistic practice has long been organized around relations of copying and variation. Well before the introduction of algorithmic systems, creative works circulated through apprentices’ exercises or workshop replicas, all intended to extend circulation and secure economic return.

As Walter Benjamin noted in his influential analysis of mechanical reproduction, “in principle a work of art has always been reproducible,” and human artifacts have always been subject to imitation (Benjamin, 1935/2018). One may argue, and rightly so, that the apprentice’s copies fall within the vicinity of imitation and repetition rather than automation. But looking at the historical context and trajectories of technologies, the distinction becomes less clear. Industrial printing, photography, film, audio cassettes or typography all introduced forms of mechanical reproduction, or in other words, the making of copies. Technologies introduce opportunities (e.g. commercialization) and costs (e.g. job loss) that artists and industries had to absorb and accommodate. Just as importantly, technologies (such as video cassettes or vinyl records) have facilitated the structure of cultural markets and industries, affecting the *means* of transmission of culture in the first place but, equally so, impacting the very *content* that industries produce for the masses. A useful lens to illuminate the technological affordances over the substance and format of cultural products is the critique over *formulas* in cultural production. Horkheimer and Adorno characterized the culture industry as organized around standardization and formula, in which apparently differentiated products were structured by common schemata that enabled efficient production and predictable consumption (Adorno & Horkheimer, 1947/1997). While not directly present in their analysis, it seems reasonable to infer that the organization of cultural markets and audiences has emerged in great part thanks to the format and means of transmission of content or cultural products.

Technologies do not determine the character of cultural goods in any simple sense. They do, however, largely condition the forms those goods can take and the ways they can circulate. The children’s picture book normally runs to 32 pages because that is what a single large press sheet yields once printed on both sides and folded. The pop song would settle at around three minutes partly because that was roughly what one side of a ten-inch 78 rpm record could hold. Whether it is the length of a movie or a song, the characteristics of the content must, in principle, remain sufficiently compatible with the technologies and infrastructures that enable its replication and circulation.

The notion of originality has been less deterministic for the sustaining of cultural markets than it may seem at first sight. In fact, the notion of originality seems to be heavily rooted in an European understanding that framed imitation as antithetical to the ‘genius’ and god-like capability of creating works of their own (Lucken, 2016). If repetition, then, has been a constant in the realm of cultural production, what demands scrutiny is the novel scale and degree of automation generative systems enable. If Winner’s seminal account brought so vividly into view the question of whether artefacts have politics of their own (Winner, 1980), we are now left, in turn, to ask whether those technologies “leave room for humans to practice politics at all” (Cohen, 2017, p. 79).

If generative models may leave less room for human intervention in the making of cultural works, the question of authorship returns with renewed force. The next section takes up this question, recalibrating it to better understand the logic and effects of algorithmic entrenchment.

## III. Debates on machine authorship

The capacities and capabilities of machines to generate outputs that audiences can digest and engage with, brings into focus the question of whether such outputs directly compete with those produced by humans, particularly as algorithmic systems increasingly generate text, video, audio, images, and related media forms. Longstanding philosophical questions (i.e., can a machine think, or create? and if so, how should such activity be recognized?) have once again become focal points of attention in academia and certainly beyond. Synthetic content is slowly but steadily taking over the public space, reducing to one degree or another the visibility of human-made cultural works. Across disciplines and professional communities, discussion have ranged from speculative inquiries into the (im)possibility of machine authorship (Gervais, 2019; Gibson, 2023), to more pragmatic responses by editorial and publishing organizations attempting to manage uncertainty around responsibility and attribution; such as publishers preventing generative systems to be credited as authors of published works (Elsevier, 2026; MIT Press, 2026). Much of this debate evokes the familiar terrain: who should be credited as the author of an AI-generated work? the human user, the system’s developer? the technical system itself?

Posthumanism and non-anthropocentric accounts may certainly provide sustained critiques challenging the assumption that creativity must be uniquely human, departing from the premise that human and artefacts co-exist and reshape one another beyond expected binary categories (Haraway, 2013). If creativity is understood as the emergence of novel forms or meanings, then technical systems designed to produce unexpected or aesthetically resonant outputs appear (at least in part) to participate in creative processes. The debates around non-human creativity are as far-reaching as intense, contending that authorship need not be anchored in human intention alone. Such arguments resonate with broader shifts in profound and contemporary debates, in which artistic creation is increasingly understood as a distributed process exceeding human intentionality and embedded in broader ecological and technological systems (Braidotti, 2013). For example, in ecological and multispecies art practices, artists often work with living organisms (such as plants) whose growth and life cycles actively shape the form and temporality of the artwork. Bonsais are one illustrative case, whereby the practitioner prunes and wires the tree. Yet the tree’s qualities that cannot be fully controlled, not even by the most experience cultivator (Derderian, 1976). They can largely control conditions, but the tree determines how it grows within those conditions.

In human/non-human configurations, artistic expression emerges through ongoing interactions between human intention and non-human living processes, rather than being fully predetermined by the artist. Generative and algorithmic practices, in this view, afford a similar environment. Artists might define initial conditions while computational systems autonomously generate forms and variations, illustrating how artistic expression emerges from human-machine assemblages rather than from human intentionality alone. Against this backdrop, computer systems fall within the scope of posthumanism accounts of artistic expression.

Yet for all their conceptual richness, these debates are detached from the more structural transformations currently underway. Much like concerns about originality and repetition, the public fascination with machine authorship, captivating as it may be, tends to foreground ontological questions at the expense of institutional ones. In practice, AI developers have shown little interest in claiming authorship or creative recognition for their systems. The question of machine authorship has, in effect, been largely and subtly organized through private ordering rather than philosophical adjudication. This resolution takes place primarily in the contractual frameworks governing generative platforms (Edwards et al., 2025).

Terms of Service (ToS) delineate how users may claim or retain rights in generated outputs, thereby stabilizing some authorship expectations. It is to be noted that ToS do not resolve the underlying question of authorship as such. Rather, they allocate contractual rights between the service provider and the user. In legal terms, they do not, by contract alone, determine ownership in rem (i.e., a property right enforceable against the world at large). Henderson and Lemley argue that the apparent allocation of ownership between model providers and users may therefore be less relevant than it initially appears (Henderson & Lemley, 2024). Pamela Samuelson mapped this terrain with notable clarity decades ago (Samuelson, 1985), and more recently has argued that, in the context of generative AI, users are often best positioned to assess and exploit the value of generated outputs, provided there is a degree of human involvement in the creative process (Samuelson, 2025).

In the United States, in particular, current copyright doctrine and administrative guidance place substantial weight on human creative contribution when determining whether an output is eligible for copyright protection. Where the user exercises sufficient creative control over the resulting expression, copyright may correspond to that human contribution. Conversely, merely entering an instruction or prompt into an AI system is unlikely, in itself, to satisfy the relevant standard of human authorship (US Copyright Office, 2025). Some contributions place strong emphasis on the need for creative choices to sustain a copyright claim (Ginsburg & Budiardjo, 2019), while others pay attention to the emergence of detailed prompt engineering (Lee, 2024). The precise metric to determine how much human intervention is needed is certainly open to debate. What remains unsettled is not whether a machine can be an author, but under what conditions a human may legitimately claim authorship and, arguably more importantly, when a work must remain authorless or in the public domain. This is an element that will be covered in the ensuing sections of this piece as one form to counter the expansion of algorithmic entrenchment.

Contemporary business models therefore are not constructed around the notion of authorship, and they depend relatively little on the recognition of AI systems as creative agents. Instead, they monetize access, particularly through subscriptions and API licenses, becoming part of existing tasks within existing industries and production pipelines.

Seen through this prism, debates about machine authorship should place automation in a wider context that accounts for the transformation of existing pipelines of work. While these transformations extend well beyond the cultural sector, cultural production constitutes a significant site for examining *how* such technologies become embedded in existing institutional and organisational arrangements, as well as *where* tensions and forms of contestation may emerge. The following section introduces algorithmic entrenchment as a concept to illuminate how cultural production is being reconfigured.

## IV.- Introducing algorithmic entrenchment

Debates around creativity and authorship have treated generative technologies as exceptional, but the problem is that they are becoming habitual and normalized. To account for this shift, a different analytic lens is required; one capable of capturing how generative technologies move from objects of controversy to taken-for-granted infrastructures. Algorithmic entrenchment refers to the gradual embedding of generative systems within established pipelines of cultural production, where their presence becomes ordinary and largely indispensable. If initial adoption patterns can strongly influence how a given technology becomes dominant (David, 1985; Arthur, 1989), then algorithmic entrenchment illustrates how such a dependency takes form in the realm of cultural production.

From a sociotechnical perspective, algorithmic entrenchment proceeds through habituation, as generative systems are incorporated into routine practices until their presence ceases to be a matter of deliberation and becomes a background condition of production. Or, evoking Star’s eloquent wording, when generative tools become “part of the background for other kinds of work” (Star, 1999). Algorithmic entrenchment reflects a recalibration of expectations. Creative actors begin to orient their work around algorithmic affordances: timelines and expected formats, prompt engineering, output generation, and post-edition. Over time, alternatives that fall outside these routines appear inefficient and professionally risky or simply outdated.

From a political economy viewpoint, algorithmic entrenchment is actively produced through economic incentives and market coordination, transforming optional tools into de facto requirements. The habituation of generative technologies reduces costs and accelerates production. Their refusal, in turn, entails opportunity costs, particularly slower production and diminished competitiveness (eg, David, 1985).[2] Hence, habituation is reinforced by market pressures that transform optional tools into baseline requirements, disciplining creative labor through convenience, not coercion.

Importantly, algorithmic entrenchment refers to the reconfiguration of existing cultural markets, and not necessarily about the creation of new ones. Generative technologies do not primarily establish novel sites of cultural production with their own norms and audiences. Instead, they insert themselves into already stabilized pipelines (eg video, design, advertising, music, photography, academic writing, etc.) where norms of quality or aesthetics, albeit diverse, are already in place. Their power lies precisely in the fact that they do not demand a rethinking of these structures but promise to operate seamlessly and frictionlessly within them. Therefore, algorithmic entrenchment inherits norms and rearranges established workflows from within.

As generative systems conform to existing formats and genres, they encounter less resistance. Precisely, the entrenchment force resides in that it does not need to persuade organizations or creators to change what counts as work and its corresponding results; it merely offers faster, and cheaper ways of producing different outputs for diverse creative industries. In other words, cultural products are created and disseminated based on existing aesthetic expectations and directed to established audiences or cultural consumers. The point is to create quicker artistic products that would otherwise take longer to concrete. Large and well-capitalized corporations are better positioned to assimilate, customize, deploy and scale these technologies, while smaller actors face pressure to adopt standardized tools under conditions not necessarily of their choosing or in line with their financial capacity. As a result, control over cultural production migrates (or at least expands)

[2] The persistence of the QWERTY keyboard reflects how early adoption created network effects and learning costs that made switching to alternative layouts economically unattractive.

from creators and institutions toward providers of algorithmic infrastructure.

## *Algorithmic entrenchment in practice*

Algorithmic entrenchment can be observed most clearly in the reconfiguration of major stakeholders in creative industries. Rather than producing long-lasting conflicts, some forms of tension over the use of generative systems increasingly give rise to new modes of collaboration. In this context, the framing of generative AI as a zero-sum threat to creativity is gradually displaced by negotiated arrangements that integrate algorithmic systems into existing cultural production pipelines. The following provides a set of instances that reflect this trend and its underlying mechanics.

A first illustration can be found in the visual and audiovisual sectors. Disney and other major studios originally pursued legal action against Midjourney (*Disney et al v Midjourney*, 2025), over the use of copyrighted images in model training, framing this as an attack on the “hard-working creative community that brings the magic of movies to life…” (*Disney et al v Midjourney*, 2025, paragraph 12). However, this position appears rather complex (and hard to reconcile) in light of Disney’s subsequent licensing agreement with OpenAI, under which it became the first major content partner and business user of Sora, OpenAI’s now-discontinued platform for video creation (OpenAI, 2025). Here, the professed concern for creative labor did not create so much of an obstacle to reach an agreement. Maintaining a video-generation platform, however, is another story – an expensive one. OpenAI discontinued Sora in 2026 (OpenAI, 2026). It was not clear whether the subscription business model of Sora would keep up with the costs associated with computing power and content moderation, particularly of videos generated by individual users. The collapse of Sora led to the frustration of the deal with Disney, but the signing of the deal ultimately shows the potential of generative models to reorganize creative labor even within major corporations. In principle, this deal would have allowed Sora users to create short videos based on Disney characters as it would have made Disney a major customer of OpenAI, using its APIs to build new products. This would have made Disney both a licensor and user of OpenAI tools, revealing the deal was rather about aligning two companies’ financial and operational interests.

Relatedly and importantly, the points of tension and subsequent contractual partnerships between cultural producers and technology developers signal that legal disputes may rather function as spaces for shaping the terms under which generative systems become embedded. In other words, the movement from lawsuits to contractual partnerships between cultural producers and AI providers suggests that legal disputes function less as attempts to halt these technologies than as arenas for negotiating the terms of their adoption. Rather than rejecting generative technologies outright, cultural incumbents seek preferential access and participation in emerging value chains. Notably and advanced above, generative systems are not positioned as alternative sites or routes of cultural production; they are incorporated into established pipelines of content creation.

A similar dynamic is observable in the music industry. Three major music players, colloquially referred to as “the big three”, Universal, Sony, and Warner, pursued separate legal action against Suno and Audio, two music generation platforms. These claims, unsurprisingly, were articulated in the idiom of copyright infringement (Schurz, 2025). Yet those disputes seem to be deriving in partnerships to leverage on those generative tools. Particularly, Universal Music Group’s legal dispute with Udio culminated not only in a compensatory settlement, but also in new licensing arrangements for AI-generated music and its commercial circulation (Universal Music Group, 2025). A platform (operating as a subscription service) is intended to be available to the wider public, powered by generative AI, allowing for user customization. This reimagined subscription service will attempt to introduce a suite of creative experiences enabling users to make remixes or covers, or even new songs using the voices of artists and compositions of songwriters participating in the deal. Warner has also signed a similar licensing agreement with Udio (Warner Music Group, 2025) , while Sony is the only one of the “Big Three” that remains in active litigation.

The experience in the music and movie industries suggest that major cultural producers may object to the outputs of generate systems at first, seeking to govern their boundaries through litigation and cease-and-desist letters. But with deals in place, they are more likely to become participants in (not only beneficiaries of) the growth of synthetic content. Against this backdrop, parties (cultural producing entities and generative model providers) enter into formal legal agreements keeping the organizational structures apart, but in practice their position within the sociotechnical arrangement becomes increasingly entangled.

If in the arenas of film and music generative models are being negotiated at the top among a handful powerhouses, advertising offers another field in which synthetic content is becoming embedded and normalized bottom-up and dispersed. Researchers have tested synthetic banner advertisements in real-world online marketing campaigns, measuring their effectiveness through click-through rates (CTRs), a metric that measures the percentage of users who click on a link after seeing it. In one study, they analyzed more than 173,000 ad impressions and compared AI-generated images with a high-quality human-made stock photo selected by an online marketing professional. They found that the best-performing model attracted substantially more clicks while costing dramatically less to the firm, in this specific study it was DALL-3 achieving an over 50% higher CTR (Hartmann et al., 2025).

Generative models expand the productive capacity of advertising, but whether that capacity translates into effective communication remains a separate question. These production advantages do not necessarily translate ipso facto into consumer acceptance. Empirical studies find that awareness that an advertisement was generated with AI can increase skepticism and negatively affect perceptions of brand credibility and attitude (Sands et al., 2026). This tension may be particularly visible in luxury advertising, where AI-generated advertisements have been perceived as requiring less effort and, consequently, as less authentic expressions of the brand (To et al., 2025). At the other end of the market, however, generative systems may be most practical precisely where advertising is more routinary and produced at greater volume. Research conducted at Meta, for example, examines the use of its AdLlama model to generate variations of human-written advertising. In a large-scale experiment, the system increased advertiser-level CTR by 6.7 percent (Jiang et al., 2025).

Individual products sold on Facebook may not be overtly expensive, yet that does not make the economic activity surrounding insignificant. Furthermore, major brands such as Coca-Cola have begun to integrate generative tools into standard advertising workflows. The significance of such adoption lies less in the content produced than in the stabilization of algorithmic assistance as a default condition of participation in high-volume cultural production (Danesi, 2024)[3].

The news and media sector offers additional examples of algorithmic entrenchment. With the widespread adoption of generative models, publishers and journalism organizations moved quickly to institutionalize their use through formal policies and enterprise software arrangements (Ananny, 2026). At the same time, journalism-adjacent organizations, including professional bodies and awards committees such as the Pulitzer, began establishing cross-organizational on acceptable practices with generative AI. The adoption of generative

[3] Well-established brands have started to leverage generative artificial intelligence and augmented reality. From Coca-Cola’s “Create Real Magic” campaign using ChatGPT and DALL-E, to Nutella’s generation of seven million unique labels, generative technologies are being used as tools of mass customization and participatory advertizing. (Danesi, 2024)

technologies goes beyond text-generation. Major news organizations are also part adopting synthetic content. Particularly, TIME has introduced an AI-generated audio briefing that converts published articles into conversational audio formats delivered through synthetic voices (TIME Staff, 2025). The Economist has also adopted text-to-speech AI service in some of its articles provided by a third-party, but it contends that humans still narrate the majority of their pieces (The Economist, 2026).

### *Normalization and stabilization*

A central outcome of algorithmic entrenchment is the normalization of generative technologies as default modes of cultural production. Normalization does not imply consensus or the resolution of conflict. Rather, it refers to a process through which generative systems become stabilized as ordinary and expected in creative work. Once normalized, these technologies cease to appear as innovations that can be simply rejected; they function instead as background conditions that structure what is considered efficient and viable. Over time, this recalibration produces a silent shift in professional metrics: what once counted as exceptional productivity becomes ordinary, and what once counted as ordinary comes to appear insufficient. Crucially, this occurs without requiring a major restructuring of the sector. Generative technologies succeed precisely because they promise continuity, not rupture.

In this sense, normalization marks the consolidation phase of algorithmic entrenchment: the moment at which generative technologies become taken for granted, not merely widespread. Cultural policy and regulatory debates are thus confronted not necessarily with the broader challenge of governing emerging technologies, but with the more difficult task of intervening in infrastructures that have already become ordinary and embedded in software practices across industries and organizational workflows.

Science and technology scholarship has emphasized how stabilization operates through mundane mechanisms that quietly reorganize fields of action and redistribute agency without requiring overt persuasion or duress (Star, 1999). Situated within this tradition, algorithmic entrenchment suggests that generative tools are less a matter of individual adoption than background conditions that shape creative work. Their influence lies precisely in their invisibility: once embedded, they operate through routine practices rather than explicit mandates.

Economic theories of technological change have long framed new technologies as forces that generate novel markets and industries, reorganizing production and giving rise to new industrial formations (Schumpeter, 1942; Perez, 2010). Historically, this has often been the case. Television, for instance, did not only create a market for devices, but also entire downstream industries and practices, including broadcast programming, new advertising formats, domestic furniture arrangements or even food, with TV tray tables and ‘TV meals’ meant to be quick and easy to eat to allow people to concentrate when watching television (Groves, 2004).

By contrast, generative technologies appear to follow a different trajectory. Rather than constituting the basis for new, relatively autonomous industries, they are predominantly integrated into existing pipelines of production and governance (particularly, though not exclusively, in cultural industries) where they function as productivity-enhancing systems. If one look at the examples highlighting in the preceding sections, generative tools are increasingly folded into stages such as drafting, editing, speech synthetizing, composing, etc; scaling (and at the same time narrowing) established workflows rather than displacing them. In this respect, generative technologies are subordinated to existing institutional arrangements rather than giving rise to a self-regulating technological or market order. Readers in economics may find this trajectory closer to Polanyi’s account of economic processes (Polanyi, 1944) than to Schumpeterian views of technology as the primary driver of new markets, insofar as value generation depends less on technological novelty than on the embedding of tools within social relations and institutional structures. Here, embedding itself becomes a central mechanism of economic value.

## V.- Spaces of contestation

The attempted normalization of generative technologies within the creative economy has not proceeded without resistance. This section examines collective bargaining and copyright as two institutional sites to disrupt the unchecked expansion of algorithmic entrenchment. Collective bargaining opens a political space within the workplace, allowing workers to negotiate the terms under which technologies are introduced and used. Copyright operates differently, by drawing legal boundaries around the forms of cultural production that can be protected and valued, i.e., by narrowing the space of protection. Neither mechanism is sufficient on its own, but together they illuminate complementary configurations of resistance.

### ***Collective action and the defense of creative agency***

Labor institutions have become an early and visible locus of resistance to the unchecked incorporation of generative technologies into the workplace. This observation is hardly new, yet it remains relevant in our current times. As historical accounts of machine-breaking movements demonstrate (Hobsbawm, 1952; Randall, 2002), the Luddites, the British workers in the early nineteenth century who resisted the introduction of machinery, were not opposed to technology per se but to the reconfiguration of production that stripped workers of agency and bargaining power.

Outside the realm of cultural production, studies have demonstrated how workers shape the introduction of technology, though the context seems more institutionally mediated than the Luddite confrontations of the nineteenth century. For instance, research has documented how dockworker unions at the Port of Rotterdam condition and repurpose intended technological affordances via mobilization and collective bargaining, even when they were not part of the initial design and deployment decisions (Gallegos-Quezada et al., 2026).

In the realm of creative practice, the Writers Guild of America (WGA) provides a particularly instructive case. The strike is paradigmatic because it combined three forms of power: institutional power rooted in the structure of labor unions, economic power reflected in bargaining leverage, and societal power generated through strong media visibility and public campaigning (Grohmann et al., 2026).

Through collective bargaining rather than outright technological refusal (Larson, 2024), the WGA has mobilized existing labor law frameworks to contest the terms under which generative AI might be integrated into creative production (WGA Memorandum of Agreement, 2023 art. 72). The 2023 Minimum Basic Agreement (MBA) codifies the contestation against the unchecked introduction of technology in workplace. It establishes, first, that neither traditional nor generative AI can be recognized as an author, and that AI-generated text cannot qualify as literary material. Second, it prevents studios from using AI-generated drafts to diminish compensation, credit, or separated rights, ensuring that writers remain legally positioned as originating authors. Third, it preserves writer autonomy by prohibiting mandatory AI use while allowing voluntary experimentation under disclosed conditions. Finally, it reserves the Guild’s right to challenge the use of writers’ works in AI training regimes (WGA Memorandum of Agreement, 2023).

Seen together, it’s easier to appreciate how these provisions interrupt the otherwise seamless insertion of generative systems into creative labor markets, denying technology providers the frictionless routinization that algorithmic entrenchment thrives upon. As Grohmann et al highlight, strikes and protests by cultural workers, from SAG-AFTRA in the US,[4] to collective representation movements like *Arte es Ética* in Spain,[5] show that cultural workers are at the forefront of struggles for worker-led AI governance, with the Hollywood strikes marking a key turning point (Grohmann et al., 2026).

The diffusion of generative technologies can simultaneously expand and scale what can be made while narrowing the conditions under which making takes place. If, as Winner argues, technological artifacts can embody political arrangements (Winner, 1980); this does not mean that politics ends once an artifact has been designed or deployed. It also raises the question of how political agency can be exercised in relation to technologies that increasingly structure the conditions of creative work. Their introduction into creative processes is therefore less a neutral or inevitable than it is political. Collective bargaining offers one promising institutional mechanism for keeping this space for politics open by giving workers a role in negotiating the adoption and limits of those technologies. In other words, it enables them to make politics around the technologies that shape their work.

Collective bargaining opens a space in which the political conditions of technological change can be unearthed and contested. But keeping this space for politics open is only one way of resisting algorithmic entrenchment. Another way concerns the space that legal institutions choose to close or narrow, i.e., the boundaries they draw around what can be protected and made valuable. The next section therefore moves from the politics of the workplace to the politics of the cultural commons, considering how copyright can serve as a disciplining boundary within a creative environment increasingly saturated by synthetic abundance.

[4] The WGA (Writers Guild of America) represents screenwriters, while the Screen Actors Guild–American Federation of Television and Radio Artists (SAG-AFTRA) represents actors and other performers. Both unions undertook major but separate strikes involving, among other issues, the use of AI in the entertainment industry.

[5] Arte es Ética is a nonprofit collective of creative professionals and visual artists in Latin America and Spain, founded in 2022 to raise awareness of generative AI’s impact on creative industries and advocate for regulation protecting artists from abusive practices (ARTesETICA, 2026).

### ***The disciplining power of Intellectual Property***

A different form of resistance operates through the boundaries that intellectual property law draws around cultural production. If collective bargaining opens a political space in which workers can contest the terms of technological adoption, copyright operates by reducing the space within which creative outputs can acquire legal protection and economic value.

As mentioned before, copyright law is premised on the link between human authorship and the expression of ideas. It has repeatedly confronted technological change by accommodating new forms of production while preserving the question of authorship at the boundary of protection. Current administrative practices in the United States concerning the protectability of AI-assisted works likewise underscore the importance of a meaningful degree of human intervention. Yet these questions are hardly new. The U.S. Copyright Office documents that, as early as 1965, developments in computing had already raised the question of whether works produced through new technologies were “written” by machines or authored by humans (US Copyright Office, 2025).

Absent human intervention, there is no copyright. In fact, the thesis has been advanced by different voices in copyright scholarship (Samuelson, 1985; Ginsburg & Budiardjo, 2019; Blaszczyk, 2023). The current guidelines of the U.S. Copyright Office point to that direction, establishing that “prompts alone do not provide sufficient human control to make users of an AI system the authors of the output” (US Copyright Office, 2025, p. 18) These requirements, however, do not preclude the use of AI as part of a creative process. Hybrid practices involving human curation and revision remain rather comfortable elements within existing doctrine and may trigger protection (US Copyright Office, 2025, p. 25). The precise threshold of human contribution, however, remains difficult to draw. This uncertainty has also emerged in Britain, where the Government has noted that copyright in computer-generated works may vest in whoever undertakes the necessary arrangements, while leaving open the question of what those arrangements must entail (Department for Science, Innovation and Technology, 2026). Yet this ambiguity may itself have a disciplining effect. Where protection depends upon meaningful human contribution, uncertainty creates pressure for that contribution to become more visible, pushing purely synthetic works towards the public domain.

There are indeed academic proposals in place to rethink intellectual property protection along a spectrum of human and machine contribution. Helman and Parchomovsky, writing in the context of patent law, propose a scalar model in which the duration of protection is calibrated to the degree of AI involvement in the inventive process (Helman & Parchomovsky, 2024). In other words, greater reliance on AI would correspond to a shorter period of exclusivity, while greater human contribution would support a longer one. Once the protection expires, the inventions enter the public domain. This proposal on patent thus makes explicit what the copyright boundary leaves rather implicit, i.e., the conditions of legal protection are contingent on the extent of human creativity or inventive agency.

The public domain does not arrest algorithmic entrenchment, nor does it impede the proliferation of synthetic material. Its significance lies in helping to determine which forms of production can acquire durable legal and economic value and which remain available as part of the common. Equally so, copyright cannot prevent algorithmic entrenchment and, as explained above, claiming copyright over synthetic content is not, in and on itself, the business model of AI providers. The potential of copyright lies on its boundary-setting capabilities and how these can shape the distribution of value and agency within the creative economy that emerges around it.

Collective bargaining and copyright are two institutional sites through which the consequences of algorithmic entrenchment can be contested. The former opens a space in which human actors can voice and shape the conditions of technological adoption; the latter helps preserve a space in which human contribution remains a condition of protection amid expanding synthetic production. Neither, however, offers a complete answer. As the preceding analysis suggests, algorithmic entrenchment also raises questions about the growing entanglement between AI providers and major cultural producers, as well as the emergence of aesthetic feedback loops within cultural production. These are not intractable problems, but they lay beyond the scope of this paper. They nonetheless mark important spaces for further inquiry, and for continued attention from scholars and policymakers.

## VI.- The challenges ahead

As analyzed in previous sections, algorithmic entrenchment explains and uncovers the process by which generative technologies are integrated into (and ultimately normalized within) existing pipelines of cultural production, without the need of creating new markets or novel modalities of consumption. In turn, unearthing the notion of algorithmic entrenchment illuminates implications for cultural policy and governmental intervention. These implications can be grouped into two interrelated domains: vertical integration and the closure of aesthetics. The former bears most directly on incumbents and entrants within the creative economy, while the latter has broader consequences for the public as audiences, citizens or cultural consumers. Neither is developed here as a primary object of analysis; rather, both indicate directions in which the policy questions raised by algorithmic entrenchment may be extended.

### *Quasi-vertical integration.*

One way to apprehend the consequences of algorithmic entrenchment is through the lens of vertical integration. As illustrated in previous sections of this piece, generative technology providers, on the one hand, and major cultural producers, on the other, are increasingly becoming intertwined. Vertical integration describes the consolidation of successive stages of production and commercialization under common control. Its competitive risks have been traditionally been framed in terms of leverage, i.e., the extension of market power from one domain into another; and foreclosure, i.e., the use of control over one stage to disadvantage rivals in adjacent markets (Khan, 2016). For example, in the apparel industry, a clothing manufacturer’s acquisition of textile mills (upstream) along with retail outlets (downstream) may trigger regulatory scrutiny. The core concern animating this doctrine, and rightly so, is that such ownership structures may foreclose rivals and diminish consumer choice. Algorithmic entrenchment, however, points to a potentially different form of vertical consolidation: one that can emerge through operational integration and technological dependence without requiring formal ownership or legal consolidation.

Algorithmic entrenchment does not require formal mergers because it can restructure the underlying dynamics of cultural production through arrangements that remain largely outside the boundaries of commercial agreements. Furthermore, contemporary practice in the United States, for example, has often favored managing rather than preventing vertical consolidation. For example, under the Obama administration, the Department of Justice approved both the *Comcast-NBCUniversal* and *Ticketmaster-Live Nation* mergers despite significant opposition. Critics argued that these deals would concentrate excessive control and enable exclusionary practices and higher prices. Nonetheless, regulators allowed the mergers to proceed subject to behavioral conditions and limited divestitures, rather than blocking them entirely (Khan, 2016). Other instances, however, show different outcomes. In an otherwise rare motion to block one potential merge altogether, the US Federal Trade Commission (FTC) filed an administrative complaint to block Nvidia’s proposed acquisition of Arm Ltd., a chip designer company, alleging that vertical integration would give Nvidia both control of a critical upstream input (Arm’s processor designs) and downstream (through the manufacturing facilities), which would compromise the neutral licensing model of chip designs (FTC, 2022).

If algorithmic entrenchment operates through workflow dependency rather than ownership, the scope for administrative and regulatory intervention becomes more difficult to delineate. Even more so as the mere existence of multiple AI providers may make intervention less immediately apparent. In this regard, algorithmic entrenchment points to a potential gap between the conditions under which competition authorities are conventionally expected to intervene and the forms of dependency that may be taking place.

Switching costs or lock-in effects are not unique to generative AI nor cultural production (Arthur, 1989; David, 1985; Opara-Martins et al., 2016). Similar dependencies arise throughout industrial production, where firms may become reliant on modalities of making and selling products, making it difficult “for a market or group of users to switch from an entrenched technology to a new one” (Cowan & Gunby, 1996, p. 527). Yet, algorithmic entrenchment provides a way of understanding how such dependency can develop within cultural production.

The costs of switching become high as downstream firms train employees on specific systems and adapt creative and business practices to the affordances and limitations of upstream tools. Although rival providers may not be formally excluded, these dependencies can nevertheless raise practical barriers to entry and expansion, allowing market power to flow through operational and technological channels rather than formal ownership structures. Importantly, the resulting pressures are not only externalized to prospective entrants or smaller market actors, as they also constrain the autonomy and competitive position of established cultural incumbents themselves.

How such forms of dependency should be recognized and addressed therefore emerges as an important question for future scholarship and policy debate.

### *Aesthetics loops*

Whereas quasi-vertical integration raises questions about how generative technologies reshape dependencies between technology providers and cultural producers, the circulation of that content also demands attention in future circles of analysis and deliberation. Aesthetic loops reshape what is produced and encountered as culture.

What remains comparatively underdeveloped in policy and scholarly debate is not the technical success of these systems that allows them to generate content, but the conditions under which that content is consumed. If generative systems are optimized to reproduce content based on previous synthetic content, the dynamic gives rise to what can be described as aesthetic loops. Certain styles are preserved because they are easier or cheaper for models to reproduce and reliably rewarded. In other words, certain aesthetics become “safe defaults” because they minimize risk for producers and platforms alike, offering predictability in both output and reception. Over time, these defaults are reinforced: what is generated most often is what is seen most often, and what is seen most often comes to define what is understood as normal or culturally relevant (Hesmondhalgh & Pratt, 2005; Hesmondhalgh, 2018).

If the aesthetic dynamics become self-reinforcing, the resulting problem may be understood as a form of cultural market failure, in which markets may underprovide forms of cultural production whose value lies precisely beyond those aesthetic loops. The experience of agriculture may offer a distant but instructive parallel. Agricultural policy illustrates how gains in aggregate productivity can coexist with vulnerabilities created by concentration, particularly where policy and subsidy structures favour large-scale production and a narrower range of outputs (McNeely, 1995). In other words, agricultural technologies have increased aggregate productivity, equally so they have eroded agricultural diversity, displacing farmer knowledge. The lesson is not that cultural production should be insulated from markets, but that markets may not, on their own, preserve forms of plurality whose value extends beyond what is immediately and economically measurable. Applied to cultural production, this suggests a possible role for public policy in sustaining forms of creation that resist optimisation precisely because their social and cultural value lies in diversity and the preservation of alternatives.

## VII.- Conclusion

The integration of generative technologies into creative production and cultural markets calls for a shift in regulatory attention. This article has argued that as generative technologies become incorporated into the workflows of creative industries, they become increasingly entrenched within the institutional apparatus of cultural production. That process of entrenchment may ultimately be more consequential than familiar debates over the legitimacy of machine-generated content. The bottom-line question speaks to the incorporation of generative technologies, and the ways these reorganize the conditions under which cultural production takes place.

The concept of algorithmic entrenchment helps illuminate how, in some sectors, initial encounters between cultural producers and AI providers have taken the form of litigation, but those points of conflict can, paradoxically, become pathways toward collaboration and even forms of joint enterprise. The pattern is visible in the progression from copyright battles over music to AI-generated streaming platforms. It is visible, too, in subtler and more incremental processes of embedding in advertising, where litigation is largely absent from the picture and entrenchment advances without major obstacles.

The entrenchment is not inevitable or uncontrollable. In this analysis, two mechanisms that may counter it have been articulated. Collective bargaining can make visible and negotiable the otherwise diffuse effects of technological adoption, allowing workers to shape the terms on which generative systems enter the workplace rather than merely responding to their consequences after the fact. Copyright doctrine offers a second, quite different form of intervention. By denying copyright protection to synthetic content in its raw form, copyright law can channel such material toward the public domain while, at least indirectly, preserving incentives for meaningful human intervention. As elaborated above, neither mechanism should be understood as a comprehensive solution. They are instead examples of how existing institutional arrangements can be mobilized to interrupt or redirect processes of algorithmic entrenchment.

Other possibilities remain to be explored. The first is the alignment of interests between AI providers and cultural producers, which produces a form of quasi-vertical integration that is not easy to interrogate through conventional antitrust analysis, because on its face it looks like cooperation rather than consolidation. The second concerns the modes of cultural expression that are displaced as generative technologies advance. Addressing that displacement will require more granular policy interventions, ones that support traditional forms of art that may be less attuned to profit maximization and scale, but that embrace the preservation of artistic plurality.

If algorithmic entrenchment reshapes how culture is produced and which forms of cultural production remain possible, then cultural policy must begin to reimagine its alternatives before those possibilities have themselves become entrenched.

## Acknowledgments

Many thanks to Lital Helman, Jiahong Cheng, Bruce Wardhaugh and Aline Iramina for their useful comments on previous versions of this paper. I also want to thank the participants of the Durham Dialogues on Law, Code and Society 2026 and IPIRA Singapore 2026, where other versions of this paper were presented. All errors remain my own.

## Notes on contributor

***Mauricio Figueroa***, PhD, is Assistant Professor of Law at Durham University, where he’s also an associate of the Leverhulme Centre for Algorithmic Life.

## Sources